# A Simulated Single-Qubit Quantum Random Number Generator with Closed-Loop Calibration and Toeplitz Extraction under Gate Over-Rotation, Drift and Readout Memory

Ragul M[1] Midhun V[1] Rishikesh M[1] Aswani Kumar Cherukuri[1,2,*]

[1]School of Computer Science Engineering and Information Systems

[2]Centre For Artificial Intelligence Research (C-FAIR)

Vellore Institute of Technology, Vellore 632014, India

[*]Email: cherukuri@acm.org

## Abstract

Quantum random number generators (QRNGs) that prepare a single qubit in an equal superposition and measure it are simple, but gate over-rotation, calibration drift and readout memory bias the raw stream and correlate successive bits. This work studies a single-qubit Ry(pi/2) generator simulated in Qiskit Aer, where measurement outcomes are drawn by the simulator's classical pseudo-random number generator, so the bits carry the correct quantum distribution but are not drawn from a physical quantum source. A hidden fault model combines a 12 degree over-rotation, a 10 degree sinusoidal drift and a readout memory q = 0.25, giving a raw lag-1 correlation of 0.11 and a Markov min-entropy of 0.50 bits per bit. A two-stage correction is evaluated: closed-loop calibration estimating the rotation error every 500 bits by inverting the Born rule, theta-hat = 2 arcsin sqrt(p-hat), then Toeplitz extraction sized by a NIST SP 800-90B min-entropy estimate. Across 20 trials of 20,000 bits in four fault scenarios, the method is the only one of six accepted in all four, retaining 0.71 bits per raw bit against 0.43 for extraction alone. Von Neumann and Peres debiasing fail once readout memory correlates successive bits. No security bound is proved for the closed-loop output.

## 1. Introduction

Session tokens, one-time passwords, nonces and encryption keys all require randomness. The security of systems which use such random data relies on this randomness, not being predictable. Therefore, a poor random number generator can compromise a system. even if the cryptographically secure algorithms used are strong. Classical Computers generate randomness by using either a pseudorandom number generator (PRNG), or by using physical randomness. The PRNG, for example, the Mersenne Twister, used in Python’s random module [1], generates a long random sequence. given a short seed and can pass many statistical tests [2], [3], but since The PRNG has a concealed internal state, and then the generated numbers are completely determined by this state. Statistical tests therefore look for patterns in the generated sequence, but cannot determine that these are calculated. Physical Randomness can be hard to model, and the unpredictability is also hard to prove. However, physical sources such as clock jitter or thermal noise are practically unpredictable.

Quantum random number generators (QRNGs) generate random numbers by measuring quantum systems. Examples of such quantum systems include superposed qubits. [4], [5], or a single photon at a beam splitter. For a qubit in a superposition of $|0\rangle$ and $|1\rangle$, the Born rule gives a 50% probability of measuring 0 and a 50% probability of measuring 1 [6]. Furthermore, randomness can also be verified. without trusting the hardware [7]. However, real quantum hardware is not perfect, yet. Hadamard-based QRNGs have been implemented and evaluated on the remote computers of IBM and Rigetti [8]-[10]. It has also been observed that the quality of the generated sequences can vary. across runs [8]. Von Neumann debiasing has also been applied to the QRNG. output before quality testing [11]. Von Neumann debiasing [12] and Peres’ iteration of Von Neumann debiasing [13] assumes independent bits. It has also It has been shown that for correlated bits these debiasing techniques fail [14]. [15].

We have implemented a single-qubit QRNG along with extensions to 8-bit integer and dice outputs and have statistically compared these to Python random number generation and have also implemented a state recovery attack. We have also modelled a flawed generator with correlated readout, drift, over-rotation and have concealed all the parameters describing the flaw from the correction algorithm. The flaw must then be deduced from the output of the generator. We use a combination of closed-loop calibration of the generator (using the generated randomness as the calibration indicator) and Toeplitz extraction with the size of the extraction based on an estimated min-entropy [16], [17]. Each component of this correction is individually ; however, we were unable to identify this combination within the gate-based QRNG implementations that have been presented in the literature [8]–[11]. We also compare our implementation to von Neumann debiasing, Peres debiasing and Toeplitz extraction using a multi-trial protocol as recommended by NIST [2], [18]. Section 2 details related work and relevant theory and outlines the differences between previous implementations and our implementation. Section 3 details the generator, circuits and correction implemented. Section 4 details the experimental implementation. Section 5 presents the results. Section 6 discusses the results and their constraints. Section 7 concludes the paper.

# 2. Background and Related Work

## 2.1 Related Work

Herrero-Collantes and Garcia-Escartin have presented an overview of QRNG implementations ranging from optical based QRNGs to QRNGs utilising radioactive decay [4]. They also discuss the amount of the generator that must be trusted. Ma et al. have also presented an overview of QRNG implementation and post-processing with a discussion of randomness in raw data and methods for extracting that randomness and estimating the amount of randomness present in the raw data [5]. Pironio et al. have also presented a device independent random number generation technique by utilising a violation of a Bell inequality and therefore do not require knowledge of the inner workings of the implemented generator [7]. However, device-independent generators inclined to be relatively slow. For most implementations of QRNGs (including the implementation in this thesis), trusted device implementations and generators are used which involve testing and modelling of the generator.

There have been several implementations of QRNGs on remote quantum computers. In [8] Tamura and Shikano looked at the output of Hadamard and measured 20-qubits on each qubit of the 20-qubit IBM devices and found the min-entropy varied over time. In [9] Kumar et al. implemented a 24-qubit QRNG on IBM’s remote and tested it using NIST SP 800-90B entropy estimation and SP 800-22 tests. In [10] Pham produced a million bits on IBM and Rigetti devices and tested them for cryptographic use. In [11], gate and boson sampling QRNGs were implemented on both IBM and Xanadu devices with von Neumann debiasing applied to the gate QRNG. All these implementations produce bits and then test the produced output. Post-processing is done either afterwards, or the device is treated as fixed whilst allowing the angle of the gate to be chosen by the experimenter. Von Neumann [12] showed that a consistent bias can be removed from independently generated bits by reading them in pairs and using 01 as 0 and 10 as 1 and ignoring 00 and 11. Peres [13] iterated this method to retrieve some of the data which is discarded by von Neumann and came close to the Shannon entropy of the source. Abbott and Calude [14] showed that von Neumann normalisation gives an exact unbiasing of independently generated bits with a consistent bias in a QRNG but only an approximate unbiasing if the bias varies. In [15] Stipčević showed that von Neumann normalisation can cause a deterioration of correlated sequences. Using the leftover hash lemma [17] seeded extractors constructed using two-universal hash functions do not require independence of the input but do require a minimum amount of min-entropy. Toeplitz hashing for post processing of QRNGs is described in [16]. Min-entropy can be estimated from data using NIST SP 800-90B [18] and the final output can be tested using NIST SP 800-22 [2] and TestU01 [3]. The Mersenne Twister MT19937 [1] has a state consisting of 624 32 bit words. Each output is an invertible function of one state word and the future state can be derived from 624 previous outputs.

## 2.2 Theoretical Background

A qubit is a unit vector in a two-dimensional complex Hilbert space [6]:

$$|\psi\rangle = \alpha|0\rangle + \beta|1\rangle, \quad |\alpha|^2 + |\beta|^2 = 1 \tag{1}$$

Measuring $|\psi\rangle$ in the computational basis gives 0 with probability $|\alpha|^2$ and 1 with probability $|\beta|^2$ (the Born rule). Each repetition of a circuit is a *shot*; the qubit is re-initialised to $|0\rangle$ before every shot, so ideal shots are independent.

$$P(0) = |\alpha|^2, \quad P(1) = |\beta|^2 \tag{2}$$

The Hadamard gate maps $|0\rangle$ to an equal superposition, giving $P(0) = P(1) = ½$:

$$H = (1/\sqrt{2})\ [[1, 1], [1, -1]], \quad H|0\rangle = (|0\rangle + |1\rangle)/\sqrt{2} \tag{3}$$

A rotation about the y-axis, $Ry(\theta)$, models a miscalibrated gate. On input $|0\rangle$, $Ry(\pi/2)$ produces the same state as H, and an over-rotation tips the state on the Bloch sphere below the equator, towards $|1\rangle$:

$$Ry(\theta)|0\rangle = \cos(\theta/2)|0\rangle + \sin(\theta/2)|1\rangle \quad \Rightarrow \quad P(1) = \sin^2(\theta/2) \tag{4}$$

Applying H to each of n qubits produces a uniform superposition over all $2^n$ bit strings. This is a product state with no entanglement, and measuring it yields a uniform n-bit integer:

$$H^{\otimes n} |0\rangle^{\otimes n} = (1/\sqrt{2^n})\ \Sigma_x |x\rangle, \quad x = 0, 1, \ldots, 2^n - 1 \tag{5}$$

Shannon entropy measures average unpredictability, while min-entropy measures the worst case: an attacker's best single guess succeeds with probability 2 raised to −Hmin. Extraction and security depend on min-entropy [18]:

$$H(X) = -\Sigma_x\, p_x \log_2 p_x, \quad Hmin(X) = -\log_2 \max_x p_x \tag{6}$$

By the leftover hash lemma [17], if an n-bit block has min-entropy at least k and h is drawn from a two-universal hash family, then h(X) is within statistical distance $\varepsilon$ of uniform, jointly with h, provided

$$m \leq k - 2 \log_2(1/\varepsilon) \tag{7}$$

Multiplication by a random $m \times n$ Toeplitz matrix over GF(2) forms such a family, and because the guarantee holds jointly with h, the seed may be public and reused [16].

## 2.3 Comparison of Methodologies

Table 1 summarises the methodology of each related study and the limitation or research gap it leaves for the problem studied here.

**Table 1.** Methodologies from related works

| S.No | Research Paper | Methodology / Contribution | Limitation / Research Gap |
| --- | --- | --- | --- |
| 1 | Herrero-Collantes and Garcia-Escartin [4] | Review of QRNG designs, from radioactive decay to optical generators, classified by how much of the device must be trusted. | Survey; does not implement or evaluate a correction method. |
| 2 | Ma et al. [5] | Survey of QRNG generation and post-processing, including how the randomness in raw output is estimated before extraction. | Survey; does not evaluate a specific gate-based generator or its faults. |
| 3 | Pironio et al. [7] | Random numbers certified by the violation of a Bell inequality, without trusting the internal workings of the devices. | Very low generation rate; impractical for routine generation. |
| 4 | Tamura and Shikano [8] | Hadamard-and-measure output of each qubit of IBM's 20-qubit cloud devices; bias differs between qubits and min-entropy changes with execution time. | Characterises the bias but does not describe a method to correct it. |
| 5 | Kumar et al. [9] | Hadamard-based 24-qubit QRNG on IBM's cloud platform, evaluated with autocorrelation, NIST SP 800-90B and NIST SP 800-22. | No post-processing or fault correction described; the device is treated as fixed. |
| 6 | Pham [10] | One million bits from IBM Manila and Rigetti Aspen-9 with a Hadamard gate on every qubit, tested for cryptographic use. | No post-processing or fault correction described. |
| 7 | Louamri et al. [11] | Comparison of gate-based (IBM) and boson-sampling (Xanadu) QRNGs, with von Neumann debiasing of the gate-based output. | Von Neumann debiasing assumes independent successive bits. |
| 8 | Von Neumann [12] | Pairing rule (01 → 0, 10 → 1, discard 00 and 11) that removes constant bias from independent bits. | Keeps at most one quarter of the input on average; fails when bits are correlated (Section 5.3). |
| 9 | Peres [13] | Iterated von Neumann procedure that recovers discarded information and approaches the Shannon entropy of the source. | Still assumes independent bits. |
| 10 | Abbott and Calude [14] | Proof that von Neumann normalisation un-biases an independent, constant-bias QRNG exactly, and only approximately when the bias drifts. | Analysis limited to von Neumann normalisation. |
| 11 | Stipčević [15] | Review of QRNGs for cryptography, noting that von Neumann debiasing can make correlated sequences worse. | Review; no correction method evaluated. |
| 12 | Ma et al. [16] | Entropy evaluation and Toeplitz-hashing extraction for QRNG post-processing. | Post-processing only: the source is not corrected, so a low-entropy source yields fewer output bits. |
| 13 | **This work** | Fault model with hidden over-rotation, drift and readout memory; closed-loop calibration of the gate angle followed by entropy-sized Toeplitz extraction. | Simulation only; fault parameters were chosen, not measured on hardware. |

Table 2 compares the correction methods by the assumption each needs. Von Neumann and Peres debiasing assume independent bits, while seeded extraction needs only a lower bound on min-entropy. The yields in the last column are the scenario D results of Section 5.3.

**Table 2.** Correction methods: required assumption, behaviour under correlated bits and yield in scenario D (drift and correlated readout).

| Method | Assumption | Output length | Correlated bits | Scenario D: pass · yield |
| --- | --- | --- | --- | --- |
| Von Neumann [12] | Independent bits, constant bias | Variable; at most ¼ of input on average | Fails: correlation becomes −0.050 | 20% · 0.20 |
| Peres [13] | Independent bits | Variable; approaches Shannon entropy | Fails in some trials | 80% · 0.80 |
| Toeplitz extraction [16], [17] | Lower bound on min-entropy | $m = \lfloor n\hat{H} \rfloor - 2 \log_2(1/\varepsilon)$ | Removed | 100% · 0.43 |
| **Ours** | Lower bound on min-entropy; controllable gate angle | As Toeplitz, with higher $\hat{H}$ after calibration | Removed | **100% · 0.71** |

# 3. Methods

## 3.1 Source and Fault Model

In each block of shots, the controller commands a rotation angle c, and the device applies $\theta_t = c + \varepsilon_t$, where the error $\varepsilon_t$ is unknown to the controller. The true outcome is 1 with probability

$$p_t = \sin^2((c + \varepsilon_t)/2), \quad \text{so with } c = \pi/2: \quad p_t = (1 + \sin \varepsilon_t)/2 \tag{8}$$

The error drifts as calibration goes stale, modelled as a sinusoid plus a random walk $W(t)$:

$$\varepsilon(t) = \varepsilon_0 + A \sin(2\pi t/T + \varphi) + W(t) \tag{9}$$

Readout memory is modelled as follows: if the previously reported bit was 1, a true 0 is reported as 1 with probability q. This represents afterpulsing in single-photon detectors and residual photons in superconducting readout resonators. The output becomes a two-state Markov chain with

$$P(1|1) = p + (1 - p)q, \quad P(1|0) = p, \quad \pi_1 = p / (1 - (1 - p)q), \quad \rho_1 = (1 - p)q \tag{10}$$

where $\pi_1$ is the long-run fraction of ones and $\rho_1$ the lag-1 autocorrelation. Table 3 defines the five scenarios used and compares the simulated device with these predictions.

**Table 3.** Fault scenarios: parameters, and predicted versus measured statistics of the raw output (mean of 20 trials × 20,000 bits).

| Scenario | Parameters | Predicted P(1) | Measured P(1) | Predicted $\rho_1$ | Measured $\rho_1$ |
| --- | --- | --- | --- | --- | --- |
| Ideal | $\varepsilon = 0$ | 0.500 | 0.499 | 0 | −0.002 |
| A: Constant bias | $\varepsilon_0 = 12°$ | 0.604 | 0.606 | 0 | +0.002 |

| Scenario | Parameters | Predicted $P(1)$ | Measured $P(1)$ | Predicted $\rho_1$ | Measured $\rho_1$ |
| --- | --- | --- | --- | --- | --- |
| B: Drifting bias | $\varepsilon_0 = 12°$, $A = 10°$, $T = 20,000$ | ≈ 0.60 | 0.602 | small | +0.013 |
| C: Correlated readout | $\varepsilon_0 = 12°$, $q = 0.25$ | 0.670 | 0.669 | +0.099 | +0.104 |
| D: Drift + correlation | all of the above | ≈ 0.67 | 0.669 | ≈ +0.10 | +0.113 |

The goal is a controller that chooses each commanded angle from past output bits only, and a post-processor $E$, such that the output $Y = E(B)$ (i) is accepted by the statistical tests in at least 92.3% of independent trials, the NIST pass-proportion bound for 20 trials at $\alpha = 0.01$ [2], and (ii) maximises the yield $\eta = |Y| / |B|$, the number of output bits per raw bit. Each output block should be $\varepsilon$-close to uniform with $\varepsilon = 2^{-32}$, which by Eq. (7) requires a valid lower bound on the min-entropy of the input.

### 3.2 Circuits

Four circuits are used (Figures 1 and 2). Each has depth two: one layer of single-qubit gates followed by measurement.

1. **Single-bit QRNG** (Figure 1a): apply H to $|0\rangle$ and measure. Per-shot memory is enabled so that bits are read in the order they were measured; aggregated counts would lose the order and corrupt pair-based post-processing.
2. **8-bit integers** (Figure 2): apply H to each of eight qubits and measure; the bit string is read as an integer from 0 to 255, uniform by Eq. (5).
3. **Dice rolls** (Figure 1c): measure three Hadamard qubits to obtain 0–7, reject 6 and 7, and map 0–5 to faces 1–6. Rejection costs 4/3 draws per roll on average but keeps each face at exactly 1/6, whereas taking the value modulo 6 would give faces 1 and 2 a probability of 2/8.
4. **Faulty source** (Figure 1b): the Hadamard gate is replaced by $Ry(\pi/2 + \varepsilon)$ with $\varepsilon = 12°$, which gives $P(1) = 0.604$ by Eq. (8).

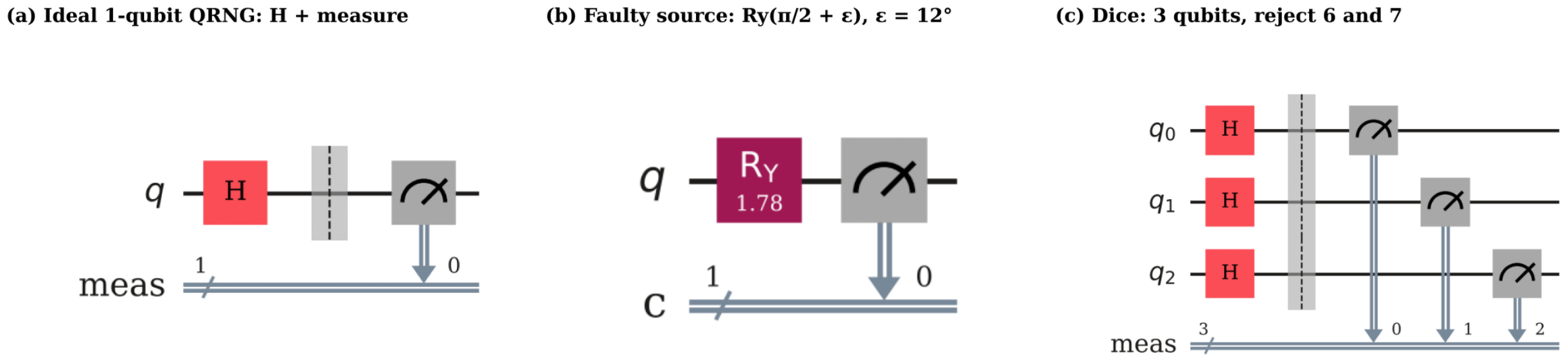

**Figure 1.** Circuits: (a) ideal single-qubit QRNG, (b) faulty source with a 12° over-rotation, (c) three-qubit circuit for dice rolls with rejection of 6 and 7.

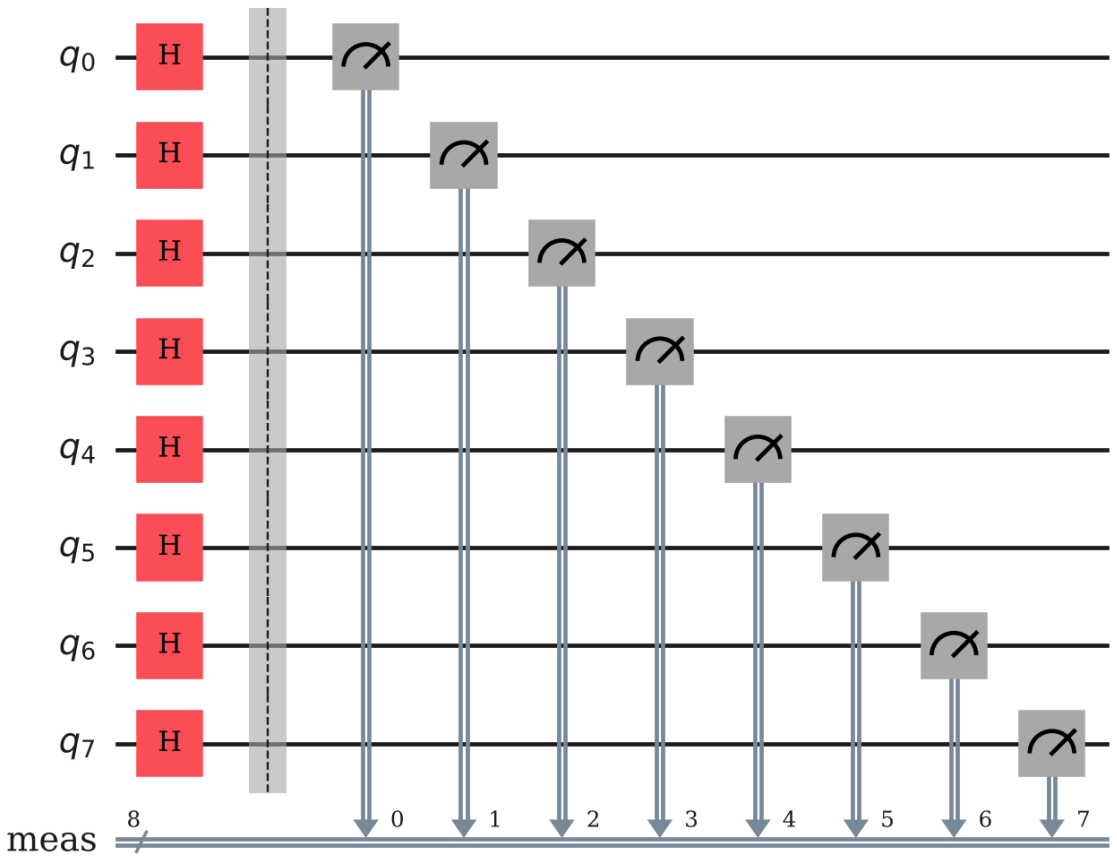

**Figure 2.** Eight-qubit circuit producing one uniform 8-bit integer (0–255) per shot.

### 3.3 Correction Algorithm

There are two phases to this algorithm (Figure 3, Algorithm 1). The first attempts to correct the source. The second steps in to correct any issues that the first cannot.

***Algorithm 1: Closed-loop calibration with entropy-sized Toeplitz extraction***

1. Initialiserequired. the commanded angle to $c \leftarrow \pi/2$. Initialise the block size to $B = 500$ and the gain to $g = 0.6$.
2. Perform B shots at angle c and determine the fraction of ones in the output, $\hat{p}$.
3. Invert the Born rule to produce an estimated effective angle and error in that angle: $\hat{\theta} = 2 \cdot \arcsin\sqrt{\hat{p}}$ and $\hat{e} = \hat{\theta} - \pi/2$.
4. Update the commanded angle to $c \leftarrow c - g \cdot \hat{e}$ and return to step 2 until the desired number of raw bits have been generated.
5. Estimate the min-entropy of the calibrated source using both the NIST SP 800-90B Markov and most-common-value estimators [18]: $\hat{H} = \min(H_MCV, H_Markov)$.
6. Divide the output into blocks of $n = 1,024$ bits and extract $m = \lfloor n \cdot \hat{H} \rfloor - 2 \log_2(1/\varepsilon)$ bits from each block as $y = T \cdot x \pmod 2$. Each row of the T matrix is a Toeplitz extraction. of a public seed. Set $\varepsilon = 2^{-32}$.

Define $n_k$ as the estimation error and $e_k$ as the remaining angle error in block k. The The update equation from step 4 becomes

$$e_{k+1} = (1 - g)\, e_k + \Delta\varepsilon_k - g\, n_k \tag{11}$$

The system is stable for $0 < g < 2$. For $g = 0.6$, the error reduces by a factor of 0.4. per block. Therefore required. A 12° error will be reduced to below 1° after three blocks. The Estimation error from 500 bits is approximately 2.6° (one standard deviation). This is Why a gain of 1 is not employed. For the greatest angle drift in scenario B (1.57° per block), the consistent-state lag is $\Delta\varepsilon/g \approx 2.6°$. No additional calibration is required. since the random bits are the calibration source.

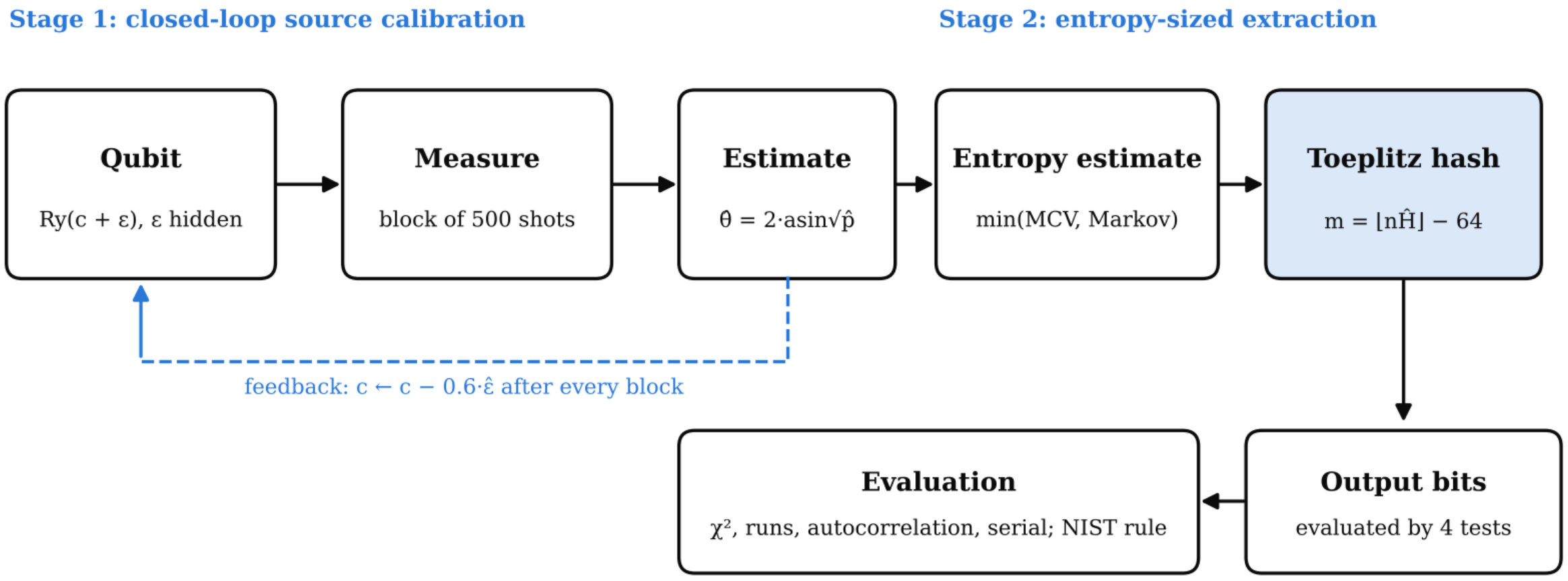

**Figure 3.** Architecture of the correction. Stage 1 estimates the rotation error from each 500-bit block and feeds a correction back to the qubit; Stage 2 estimates min-entropy and applies Toeplitz hashing. The output is evaluated by four statistical tests.

Four baselines are compared: von Neumann debiasing [12], Peres' iterated procedure [13] with recursion depth 8, Toeplitz extraction applied directly to the raw stream, and calibration alone without extraction.

### 3.4 Implementation

The system is written in Python using Qiskit 2.x [19] and Qiskit Aer for circuit construction and simulation, NumPy and SciPy for statistics, pandas for results, and Matplotlib for figures. Three backends are used. The ideal simulator, Qiskit Aer's AerSimulator, computes exact Born-rule probabilities and samples outcomes. The faulty-device model runs Ry circuits on Aer with hidden, time-varying angles and applies the readout-memory model to the measured stream; the correction code can only command angles and read bits. The noisy simulator adds an Aer noise model typical of superconducting devices: thermal relaxation with T1 = 100 µs and T2 = 80 µs during the 50 ns gate and the 1 µs measurement, and asymmetric readout error with $P(\text{read } 1 \mid 0) = 0.02$ and $P(\text{read } 0 \mid 1) = 0.05$. No physical quantum processor was used, and Aer draws measurement outcomes with a classical pseudo-random generator; Section 6.2 discusses the consequences.

## 4. Experimental Setup

Table 4 lists the experimental parameters. Each scenario was run for 20 independent trials of 20,000 raw bits, with fixed seeds.

**Table 4.** Experimental parameters.

| Parameter | Value |
| --- | --- |
| Qubits per circuit | 1 (bits, faulty source), 3 (dice), 8 (bytes) |
| Raw bits per trial | 20,000 (simulated in 250-shot chunks) |
| Independent trials per scenario | 20, with fixed seeds |
| Fault parameters | $\varepsilon_0 = 12°$, drift $A = 10°$ over $T = 20,000$ shots plus 0.15° random walk, readout memory $q = 0.25$ |
| Calibration | block $B = 500$ bits, gain $g = 0.6$ |
| Extraction | Toeplitz, $n = 1,024$, $\varepsilon = 2^{-32}$, min-entropy = min(MCV, Markov) |
| Peres recursion depth | 8 |
| Statistical tests | monobit $\chi^2$, runs, lag-1 autocorrelation, NIST serial ($m = 2$); $\alpha = 0.01$ |
| Acceptance criterion | pass proportion $\geq 0.99 - 3\sqrt{(0.99 \times 0.01 / 20)} = 0.923$, i.e. $\geq 19$ of 20 trials |
| Quantum vs classical samples | 100,000 bits, 20,000 bytes, 12,000 dice rolls per generator |

Uniformity is measured by the chi-square statistic and p-value (1 degree of freedom for bits, 255 for bytes, 5 for dice) and by histograms. Entropy is reported as Shannon entropy and as min-entropy estimated with the NIST SP 800-90B most-common-value (MCV) and Markov estimators [18]; the MCV estimate uses a 99% upper confidence bound, so even perfect data of finite length score slightly below 1 bit per bit. Independence is tested with the runs test, the lag-1 autocorrelation, and the NIST serial test [2]. A method is accepted in a scenario if the share of trials passing all four tests at $\alpha = 0.01$ reaches the NIST bound of 0.923. Yield $\eta$ is the number of output bits per raw bit. Predictability is the hit rate of a state-recovery attack on future dice rolls, for which chance is 1/6.

# 5. Results

## 5.1 Quantum and Classical Generators

Table 5 compares the ideal QRNG with Python's random module, and Figure 4 shows the histograms. Every chi-square p-value exceeds $\alpha = 0.01$, the Shannon entropy is within 0.01 bits of its maximum in every case, and the histograms are flat within sampling noise. The classical bit stream's p-value of 0.014 passes at $\alpha = 0.01$; a good generator produces a value this low in about one test in seventy.

**Table 5.** Quantum versus classical output. Bits: 100,000 per generator; 8-bit values: 20,000; dice: 12,000. Maximum entropies are 1, 8 and 2.585 bits.

| Output | Generator | $\chi^2$ (df) | p-value | Shannon H (bits) | Min-entropy (bits) |
|---|---|---|---|---|---|
| Bits | Quantum | 0.16 (1) | 0.686 | 1.0000 | 0.987 |
| Bits | Classical | 6.08 (1) | 0.014 | 1.0000 | 0.977 |
| 8-bit values | Quantum | 239.3 (255) | 0.753 | 7.991 | 7.601 |
| 8-bit values | Classical | 243.9 (255) | 0.680 | 7.991 | 7.520 |
| Dice | Quantum | 5.49 (5) | 0.359 | 2.5846 | 2.549 |
| Dice | Classical | 2.92 (5) | 0.713 | 2.5848 | 2.563 |

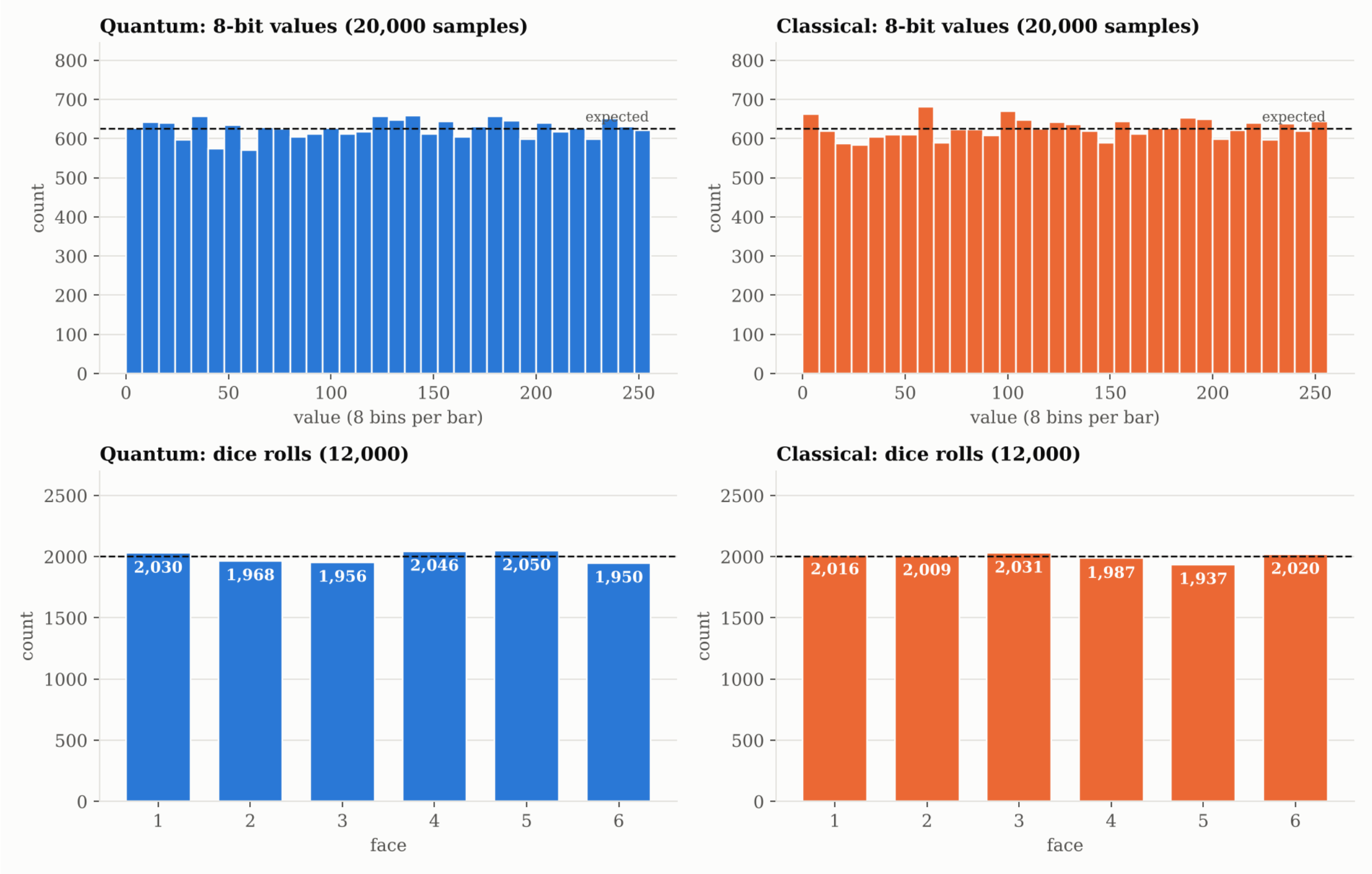

**Figure 4.** Histograms of outcomes. Top: 8-bit values grouped into 32 bins of 8; bottom: dice faces. Blue: QRNG; orange: Python random. Dashed lines mark the expected count.

The generators differ in predictability. We observed 624 consecutive 32-bit outputs of Python's generator, inverted its tempering function, and loaded the recovered state into a clone. The clone predicted the next 1,000 dice rolls with **1,000 of 1,000** correct. The same attack on 624 words of QRNG output gave 162 correct predictions out of 1,000, consistent with the chance rate of 1/6 (166.7).

## 5.2 Constant Bias

Table 6 gives the statistics before and after correction for scenario A, a constant 12° over-rotation. The raw output, with 60.6% ones, a chi-square statistic of 902, and a Markov min-entropy of 0.72 bits per bit, fails every trial. Every correction removes the bias: chi-square values fall below 1.5, median p-values rise above 0.2, and Shannon entropy returns to 1.000. The methods differ mainly in yield: von Neumann keeps 0.24 bits per raw bit and Toeplitz alone 0.62, while Peres, calibration alone, and our method each keep about 0.87.

**Table 6.** Before and after correction, scenario A (constant bias). Means over 20 trials; p-value is the median monobit p-value.

| Method | Output bits | P(1) | $\chi^2$ | p-value | Shannon H | Min-entropy (Markov) | Trials passing |
| --- | --- | --- | --- | --- | --- | --- | --- |
| Raw | 20,000 | 0.606 | 901.6 | $< 10^{-9}$ | 0.967 | 0.721 | 0% |
| Von Neumann | 4,765 | 0.500 | 0.57 | 0.766 | 1.000 | 0.977 | 100% |
| Peres | 17,299 | 0.499 | 1.07 | 0.500 | 1.000 | 0.987 | 100% |
| Toeplitz | 12,418 | 0.500 | 0.89 | 0.582 | 1.000 | 0.983 | 95% |
| Calibration only | 20,000 | 0.504 | 1.43 | 0.227 | 1.000 | 0.983 | 100% |
| Ours | 17,492 | 0.499 | 0.67 | 0.561 | 1.000 | 0.986 | 95% |

## 5.3 Drift and Correlated Readout

Table 7 repeats the comparison for scenario D, which combines all three faults. The raw output also carries a lag-1 correlation of +0.113, and its Markov min-entropy falls to 0.50 bits per bit. Von Neumann and Peres still produce unbiased output, but von Neumann turns the positive correlation into a negative one (−0.050), and both fail the independence tests in most trials. Calibration alone removes the bias but raises the correlation to +0.144. Only Toeplitz extraction and our method pass every trial; ours keeps 0.71 bits per raw bit, compared with 0.43 for Toeplitz extraction.

**Table 7.** Before and after correction, scenario D (drift and correlated readout). Means over 20 trials.

| Method | Output bits | P(1) | $\chi^2$ | Lag-1 corr. | Min-entropy (Markov) | Trials passing | Yield $\eta$ |
| --- | --- | --- | --- | --- | --- | --- | --- |
| Raw | 20,000 | 0.669 | 2293 | +0.113 | 0.502 | 0% | 1.00 |
| Von Neumann | 3,918 | 0.500 | 0.40 | −0.050 | 0.930 | 20% | 0.20 |
| Peres | 15,964 | 0.500 | 0.48 | −0.015 | 0.977 | 80% | 0.80 |
| Toeplitz | 8,535 | 0.497 | 0.95 | +0.001 | 0.978 | 100% | 0.43 |
| Calibration only | 20,000 | 0.507 | 4.22 | +0.144 | 0.792 | 0% | 1.00 |
| Ours | 14,191 | 0.502 | 0.99 | −0.000 | 0.983 | 100% | 0.71 |

## 5.4 All Scenarios

Figure 5 and Table 8 summarise all four fault scenarios. With independent bits (A and B) every correction is accepted, and Peres is as efficient as our method. Once readout memory introduces correlation (C and D), von Neumann and Peres fail. Toeplitz alone misses the bound by one trial in scenario C and keeps less than half of the bits, whereas our method is accepted with a yield of 0.71. Ours is the only method accepted in all four fault scenarios. In the ideal control scenario every method is accepted.

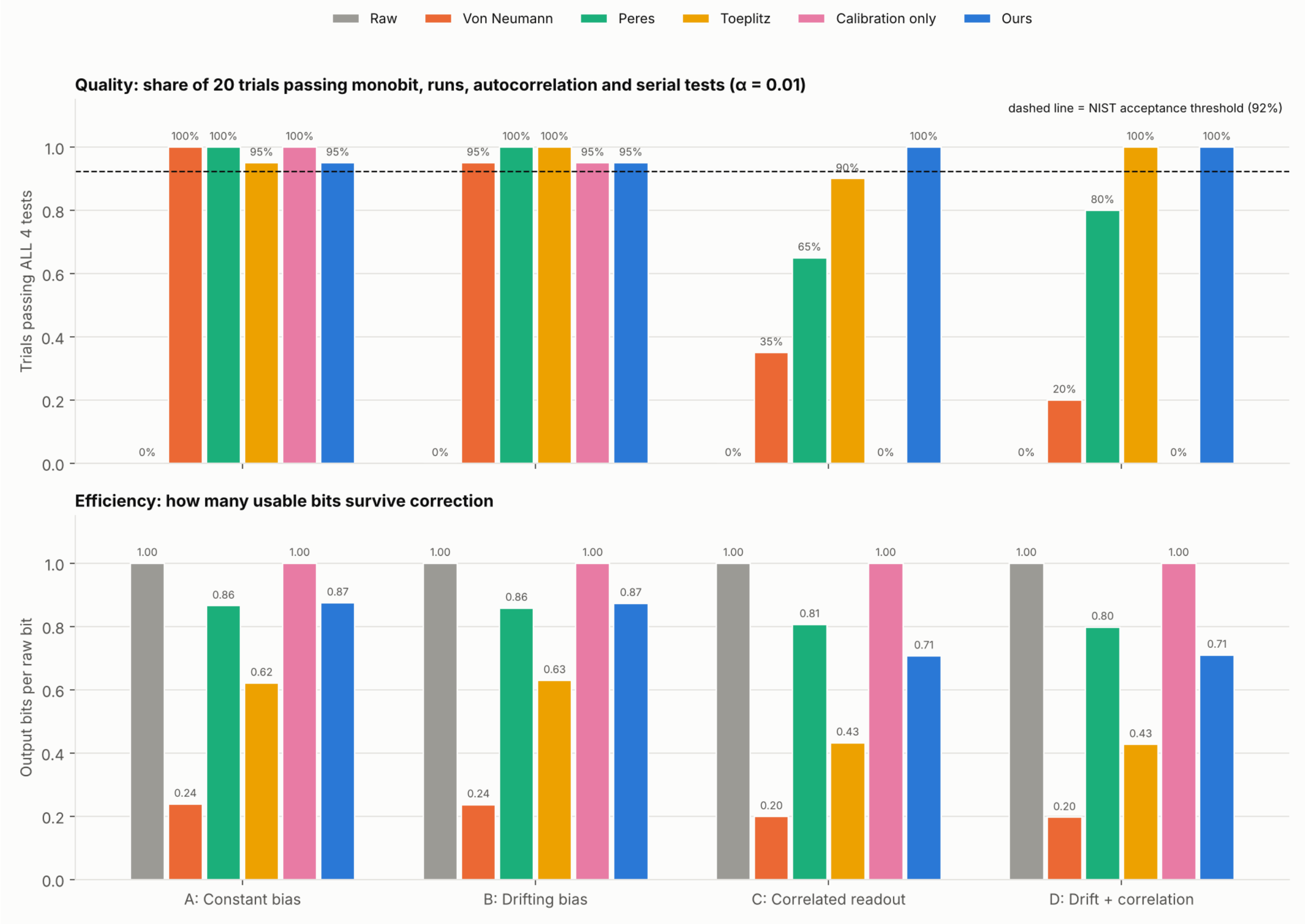

**Figure 5.** Quality (top: share of 20 trials passing all four tests; dashed line: NIST acceptance bound) and yield (bottom: output bits per raw bit) for six methods in four fault scenarios.

**Table 8.** Share of trials passing all tests · output bits per raw bit, for each method and scenario. Acceptance requires ≥ 92%.

| Method | A: Bias | B: Drift | C: Readout memory | D: Drift + memory |
| --- | --- | --- | --- | --- |
| Von Neumann | 100% · 0.24 | 95% · 0.24 | 35% · 0.20 | 20% · 0.20 |
| Peres | 100% · 0.86 | 100% · 0.86 | 65% · 0.81 | 80% · 0.80 |
| Toeplitz | 95% · 0.62 | 100% · 0.63 | 90% · 0.43 | 100% · 0.43 |
| Calibration only | 100% · 1.00 | 95% · 1.00 | 0% · 1.00 | 0% · 1.00 |
| **Ours** | **95% · 0.87** | **95% · 0.87** | **100% · 0.71** | **100% · 0.71** |

Figure 6 shows the calibration loop in one trial of scenario B. The controller never observes the hidden error, yet its correction tracks the drifting error, which sweeps from about 2° to 22°, to within a few degrees. The rolling fraction of ones stays near 0.5, while the uncorrected source reaches about 0.72. Figure 7 shows the autocorrelation in one trial of scenario D: the raw stream starts at +0.11, von Neumann output is pushed to −0.05, outside the 99% band for independent bits, and our output stays inside the band at every lag.

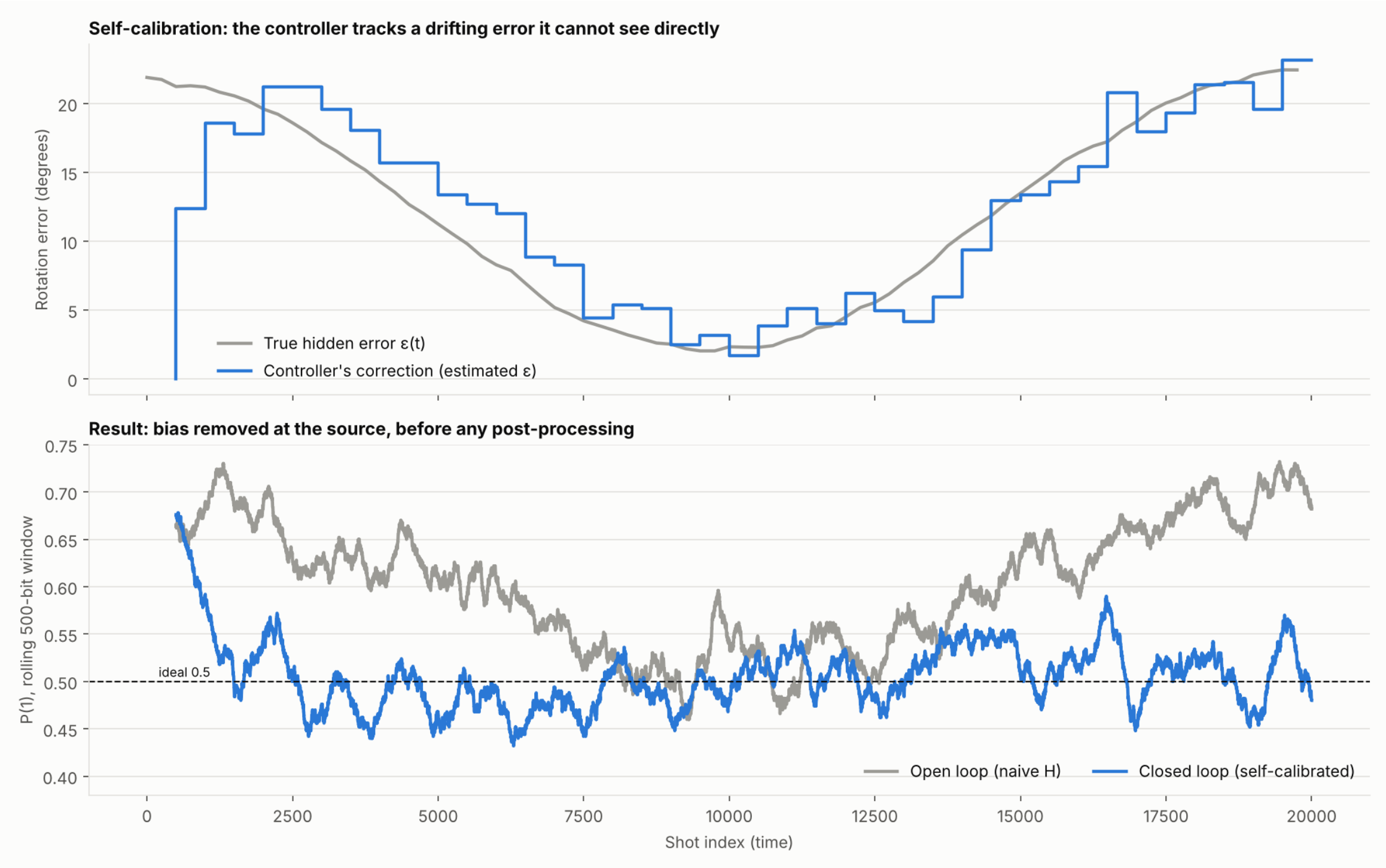

**Figure 6.** Closed-loop calibration in one trial of scenario B. Top: true hidden error (grey) and the controller's correction (blue). Bottom: rolling fraction of ones (500-bit window) without and with calibration.

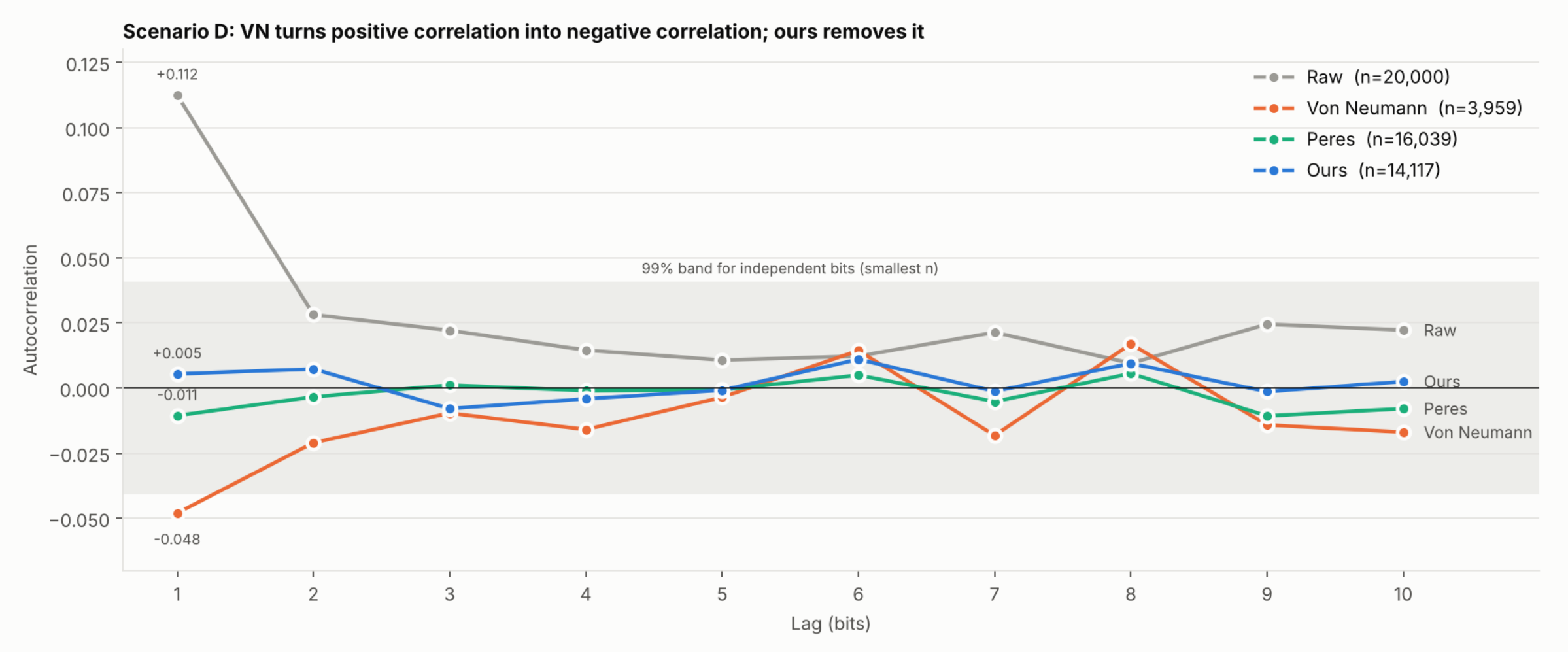

**Figure 7.** Autocorrelation at lags 1–10 for one trial of scenario D. The shaded band is the 99% range expected for independent bits at the smallest sample size.

## 5.5 IBM-Like Noise Model

The fault model corresponds to three noise sources of quantum hardware: gate error appears as the over-rotation $\varepsilon$, decoherence and calibration drift appear as the time-varying $\varepsilon(t)$, and readout imperfection as the memory q. To test the method under a conventional noise model, 20 further trials were run on the noisy simulator of Section 3.4 (Table 9). Energy relaxation during measurement turns some $|1\rangle$ outcomes into 0, and together with the asymmetric readout error this biases the raw output to 48.0% ones, enough to fail every trial at 20,000 bits. This noise acts on each shot independently and produces no correlation, so every correction is accepted. Our method keeps 0.88 bits per raw bit, Peres 0.90, and calibration alone, which needs no extraction when bits are independent, keeps all of them.

**Table 9.** Results under an IBM-like noise model ($T1 = 100$ µs, $T2 = 80$ µs, readout error 2% / 5%). Means over 20 trials × 20,000 raw bits.

| Method | P(1) | Min-entropy | Trials passing | Yield $\eta$ |
| --- | --- | --- | --- | --- |
| Raw | 0.480 | 0.918 | 0% | 1.00 |
| Von Neumann | 0.497 | 0.930 | 100% | 0.25 |
| Peres | 0.500 | 0.964 | 100% | 0.90 |
| Toeplitz | 0.500 | 0.962 | 100% | 0.83 |
| Calibration only | 0.499 | 0.971 | 100% | 1.00 |
| Ours | 0.500 | 0.963 | 100% | 0.88 |

# 6. Discussion

## 6.1 Interpretation

The QRNG and Mersenne Twister were found to be statistically indistinguishable, but one was predicted flawlessly. Statistical tests look for patterns in the data. Unpredictability is a property of the source. A test can identify an error in a source, but only a physical argument (such as the Born rule) can identify unpredictability of the source. Von Neumann outputs are uncorrelated due to a stationary Markov source: $P(01) = \pi_0 P(1|0) = \pi_1 P(0|1) = P(10)$. However, successive outputs are correlated. Given 01, the next output ends in 1. Due to positive correlation, with high probability the next pair will begin with 1, and if it does not, then it must be 10. This leads to too much alternation in the output and can explain the failure of the autocorrelation and runs tests and the measured correlation of −0.05. The correlation degrades with only calibration. In order for the measured fraction of ones to be ½ under readout memory q, the effective probability must be decreased to $p* = (1 - q)/(2 - q) = 0.43$ by the controller by setting $\pi_1$ to ½ in Eq. (10). The measured correlation is then $\rho_1 = (1 - p*)q = 0.143$ compared to the measured 0.144. This provides some verification of the model as well. The two steps work synergistically. Calibration eliminates bias at the source and increases the Markov min-entropy for scenario D from 0.50 to 0.79 bits per bit. This allows the extractor to produce approximately 745 bits of output instead of only 450 bits for each 1,024-bit block. This explains the 1.65× increase in the output. The extraction step eliminates the remaining correlation not eliminated by calibration. If the noise is uncorrelated (scenarios A, B and the IBM-like source), only calibration or Peres is necessary and is less expensive. If the noise is correlated, only the entropy amount of extraction is safe. This suggests an adaptive system that uses health checks to determine if extraction should take place. A second trade-off exists in the security parameter. Each factor of two change in $\varepsilon$ requires two bits per block. For example, $\varepsilon = 2^{-32}$ requires 64 out of every 1,024 bits.

### 6.2 Limitations

The measurements performed by Qiskit Aer employ a classical pseudo-random number generator in order to simulate the measurement results. As a consequence the bits generated possess the correct quantum distribution but are not drawn from a physical quantum source. This work implements a QRNG with correction and does not generate certified randomness. Fault parameters were selected rather than measured as a physical quantum device was not employed. The readout memory $q = 0.25$ was selected to be larger than in actual hardware in order to exhibit its effects within 20,000 bits. For independent bits Peres performs as efficiently as this method however the yield gain is only apparent for correlated noise. The length of the output provided by the extractor relies on estimates of statistical min-entropy. The use of closed-loop feedback introduces a dependence of the angle for each block on previous outputs. There is no formal bound on the conditional min-entropy for this feedback mechanism. Only large discrepancies were found for 20 experiments with 4 partly overlapping tests. Neither the complete TestU01 nor the complete NIST SP 800-22 test suite was performed. The security parameter, block length and gain were selected based on reasoning rather than by parameter searching.

## 7. Conclusions

An implementation of a Hadamard-based QRNG, a dice-based extension of the QRNG and an 8-bit extension of the QRNG all produced output that appeared uniform. Python's random module also produced uniform output. 624 values of Python's random number generator were shown to be sufficient to determine the next 1,000 dice values produced by the generator with no error. For a simulated imperfect source that suffers from over-rotation, drift and correlated readout, both von Neumann and Peres debiasing failed for successive bits that were correlated. For all 4 fault models closed-loop calibration followed by entropy-sized Toeplitz extraction was successful. In the worst case 0.71 bits were retained per raw bit while the yield for this method was 1.65 times the yield of extraction alone. For an IBM-like noise model 0.88 bits were retained per raw bit. The results presented are for a simulator with manually selected fault parameters. The yield gain has yet to be observed for hardware.Future work will run the circuits on IBM quantum processors to measure real fault parameters, apply the full NIST SP 800-22 and TestU01 batteries, add continuous NIST SP 800-90B health tests that enable extraction only when needed, and bound the conditional min-entropy under closed-loop feedback.

# Code and Data Availability

The complete source code, simulation scripts, generated datasets, and all figures used in this study are publicly available at:

https://github.com/RagulMcodes/True-Quantum-random-number

The repository is permanently accessible to all under an open-source license. No external datasets were used; all data were generated by the provided code with fixed random seeds to ensure full reproducibility.

# Originality Statement

The authors confirm that this work is original. The closed-loop calibration approach combined with entropy-based Toeplitz extraction, the fault models we introduced, the experimental design, and the analysis are our own contribution and have not been published or submitted elsewhere.

# AI Usage Statement

We used a generative AI tool to help polish the language and improve the clarity of a few sections of the manuscript. All of the scientific ideas, mathematical models, algorithms, code, experiments, statistical analysis, and conclusions were developed and verified entirely by the authors. We take full responsibility for the content of this paper.

# References

[1] M. Matsumoto and T. Nishimura, “Mersenne Twister: A 623-dimensionally equidistributed uniform pseudo-random number generator,” ACM Trans. Model. Comput. Simul., vol. 8, no. 1, pp. 3–30, 1998.

[2] L. E. Bassham et al., “A statistical test suite for random and pseudorandom number generators for cryptographic applications,” NIST Special Publication 800-22 Rev. 1a, 2010.

[3] P. L’Ecuyer and R. Simard, “TestU01: A C library for empirical testing of random number generators,” ACM Trans. Math. Softw., vol. 33, no. 4, art. 22, 2007.

[4] M. Herrero-Collantes and J. C. Garcia-Escartin, “Quantum random number generators,” Rev. Mod. Phys., vol. 89, no. 1, p. 015004, 2017.

[5] X. Ma, X. Yuan, Z. Cao, B. Qi, and Z. Zhang, “Quantum random number generation,” npj Quantum Inf., vol. 2, p. 16021, 2016.

[6] M. A. Nielsen and I. L. Chuang, Quantum Computation and Quantum Information, 10th anniversary ed. Cambridge, U.K.: Cambridge Univ. Press, 2010.

[7] S. Pironio et al., “Random numbers certified by Bell’s theorem,” Nature, vol. 464, pp. 1021–1024, 2010.

[8] K. Tamura and Y. Shikano, “Quantum random numbers generated by a cloud superconducting quantum computer,” arXiv:1906.04410, 2019.

[9] V. Kumar, J. B. B. Rayappan, R. Amirtharajan, and P. Praveenkumar, “Quantum true random number generation on IBM’s cloud platform,” J. King Saud Univ. Comput. Inf. Sci., vol. 34, no. 8, pp. 6453–6465, 2022.

[10] A. Pham, “Cloud quantum computer random number generation for cryptography,” M.S. thesis, Harvard Univ., Cambridge, MA, USA, 2022.

[11] M. M. Louamri, A. Boussahi, N. E. Belaloui, A. Tounsi, and M. T. Rouabah, “A study of gate-based and boson sampling quantum random number generation on IBM and Xanadu quantum devices,” arXiv:2507.03823, 2025.

[12] J. von Neumann, “Various techniques used in connection with random digits,” Nat. Bur. Stand. Appl. Math. Ser., vol. 12, pp. 36–38, 1951.

[13] Y. Peres, “Iterating von Neumann’s procedure for extracting random bits,” Ann. Statist., vol. 20, no. 1, pp. 590–597, 1992.

[14] A. A. Abbott and C. S. Calude, “Von Neumann normalisation of a quantum random number generator,” Computability, vol. 1, no. 1, pp. 59–83, 2012.

[15] M. Stipčević, “Quantum random number generators and their use in cryptography,” arXiv:1103.4381, 2011.

[16] X. Ma, F. Xu, H. Xu, X. Tan, B. Qi, and H.-K. Lo, “Postprocessing for quantum random-number generators: Entropy evaluation and randomness extraction,” Phys. Rev. A, vol. 87, no. 6, p. 062327, 2013.

[17] R. Impagliazzo, L. A. Levin, and M. Luby, “Pseudo-random generation from one-way functions,” in Proc. 21st ACM Symp. Theory Comput. (STOC), 1989, pp. 12–24.

[18] M. S. Turan et al., “Recommendation for the entropy sources used for random bit generation,” NIST Special Publication 800-90B, 2018.

[19] A. Javadi-Abhari et al., “Quantum computing with Qiskit,” arXiv:2405.08810, 2024.

# Appendix A: Screenshots of the Live Demonstration

The figures below are screenshots of the Streamlit application, in which every value is produced by running the circuits on the Qiskit Aer simulator when the page is used.

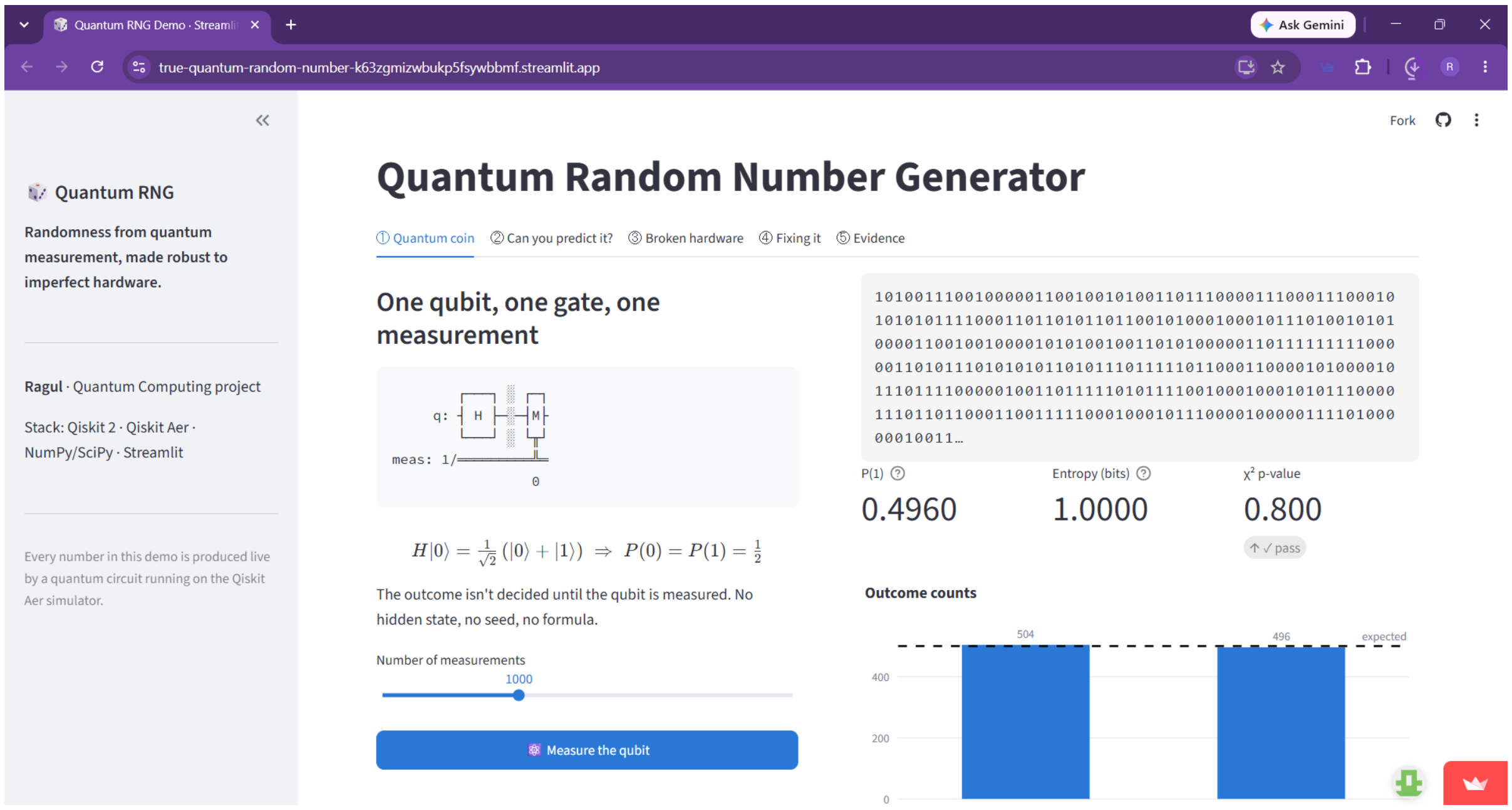

**Figure A1.** Quantum coin tab: the single-qubit Hadamard circuit measured 1,000 times, giving $P(1) = 0.4960$, Shannon entropy 1.0000 and a chi-square p-value of 0.800.

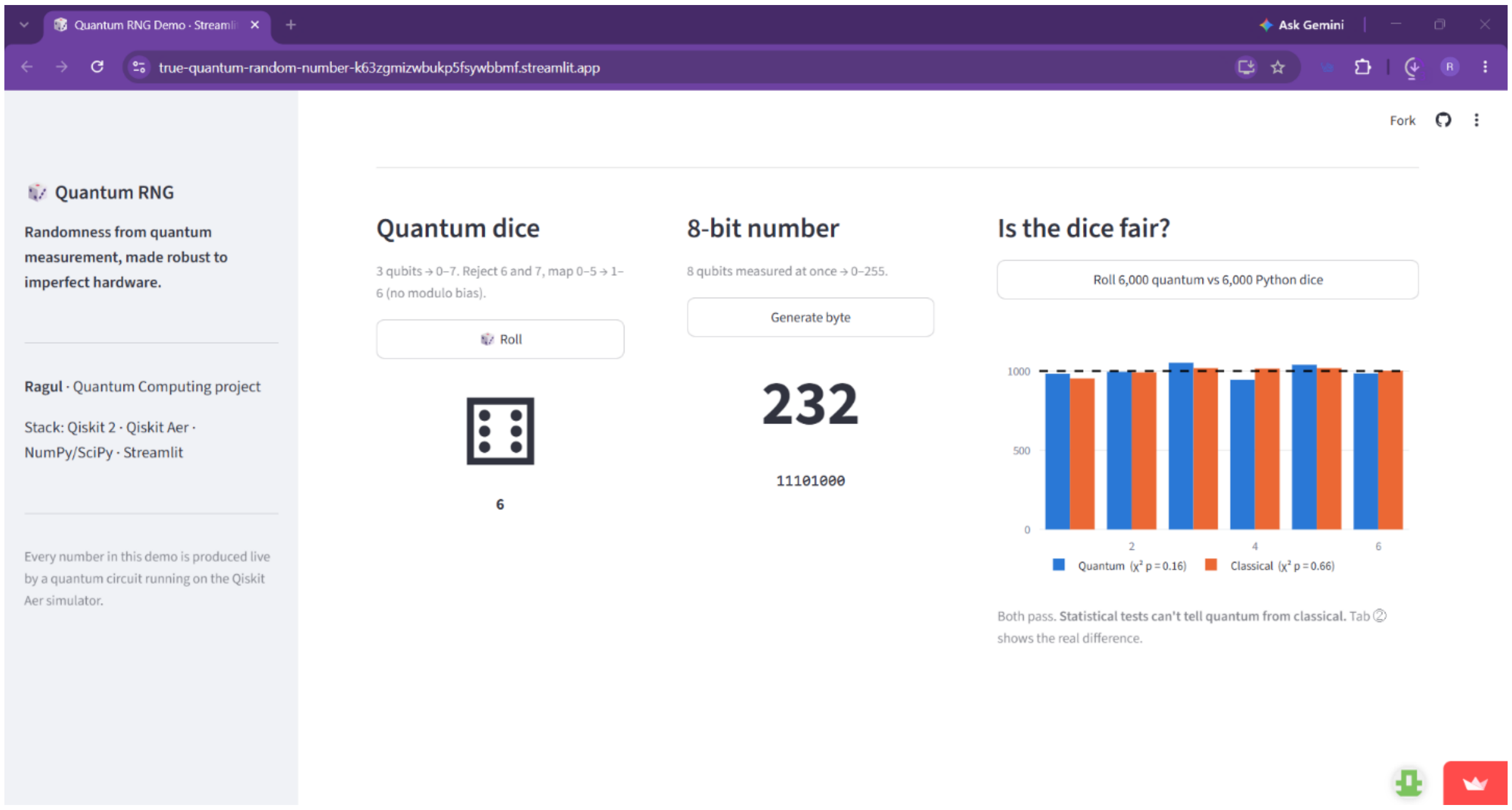

**Figure A2.** Quantum dice with rejection of 6 and 7, an 8-bit number from eight qubits, and 6,000 quantum versus 6,000 Python dice rolls ($\chi^2$ $p = 0.16$ and $0.66$).

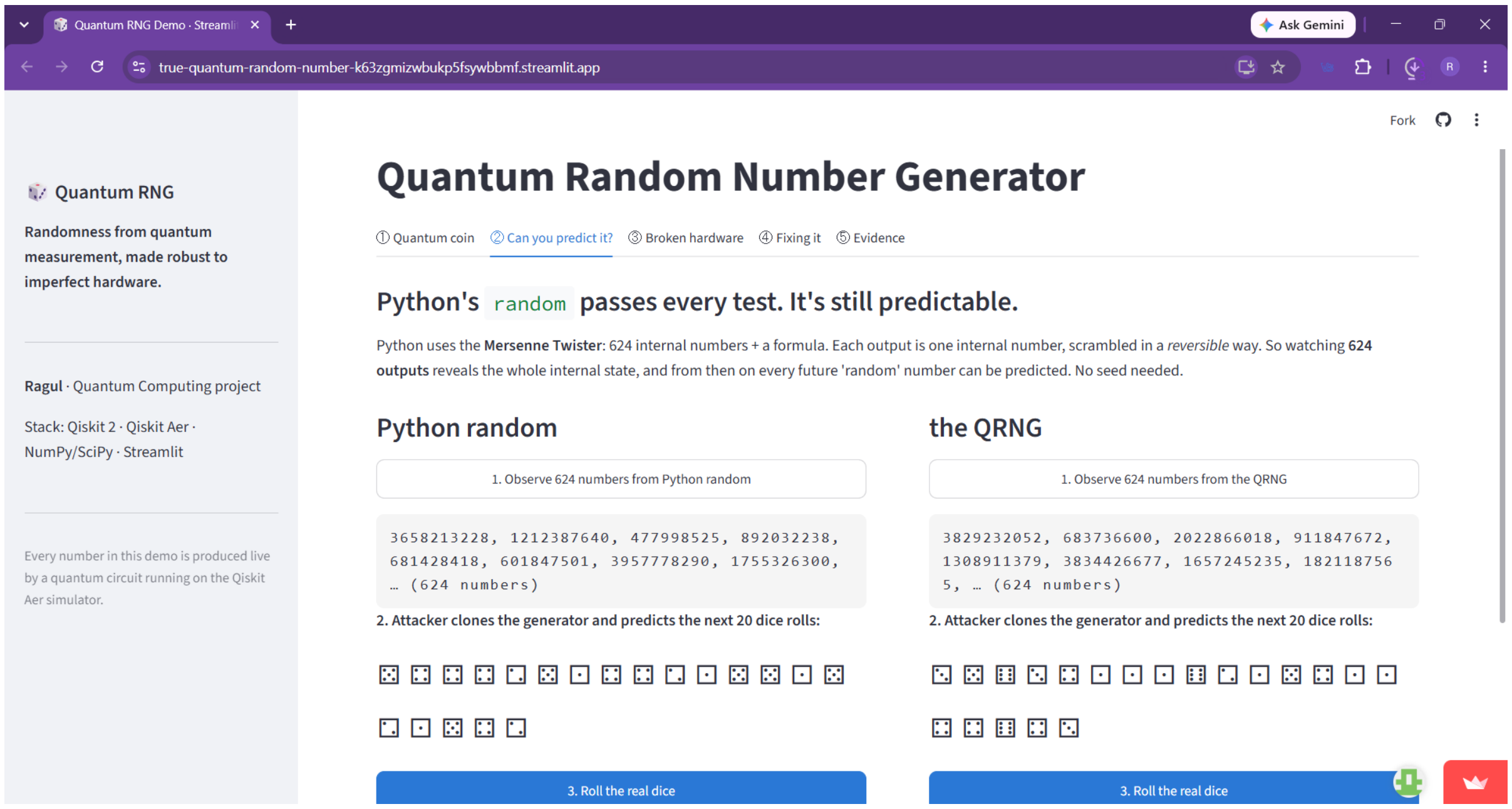

**Figure A3.** Prediction attack, step 1: 624 outputs observed from Python random and from the QRNG, and the attacker's predictions of the next 20 dice rolls.

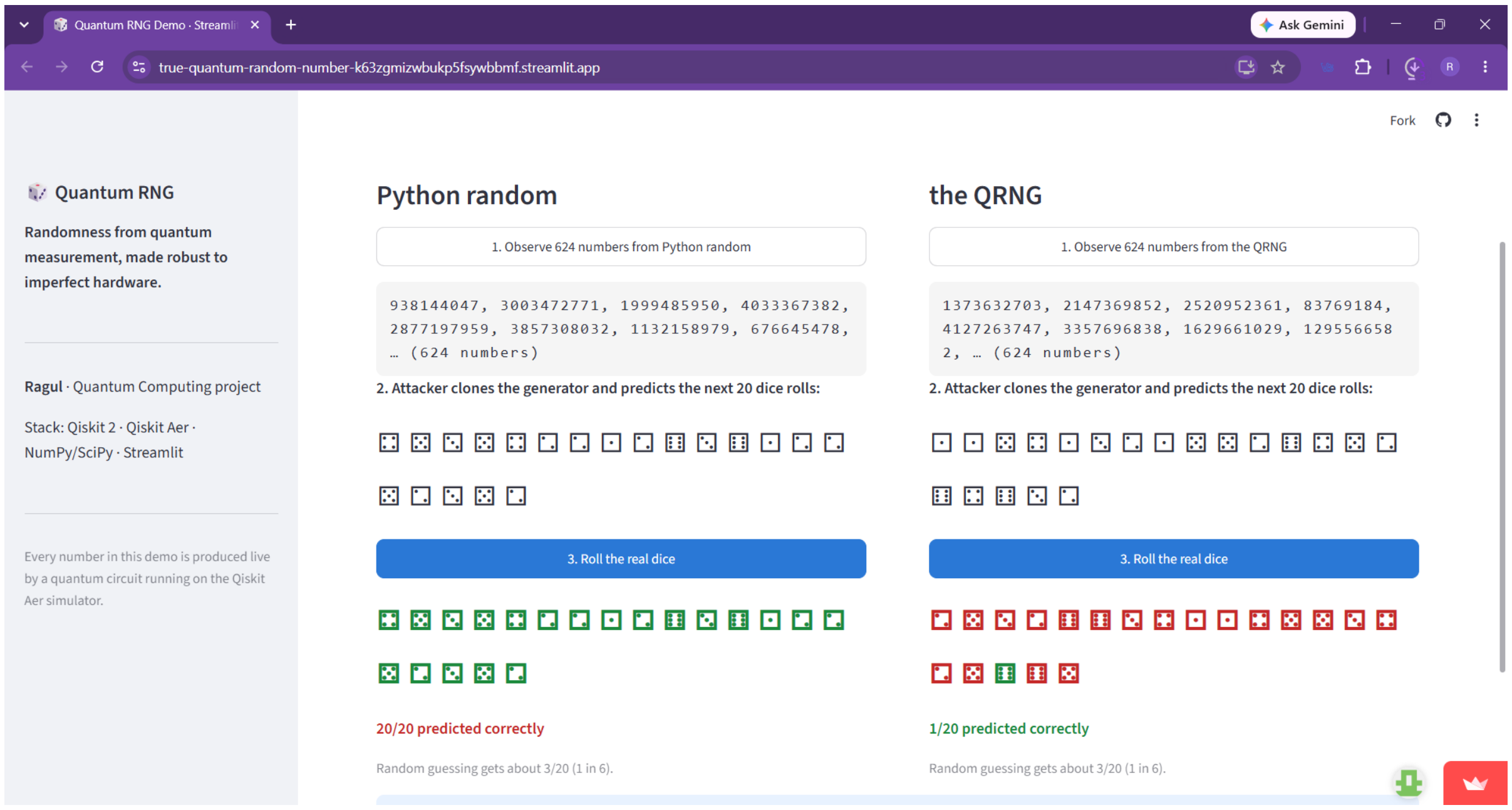

**Figure A4.** Prediction attack, step 2: the real rolls. The cloned Mersenne Twister predicts 20 of 20 Python rolls; the same attack gets 1 of 20 QRNG rolls.

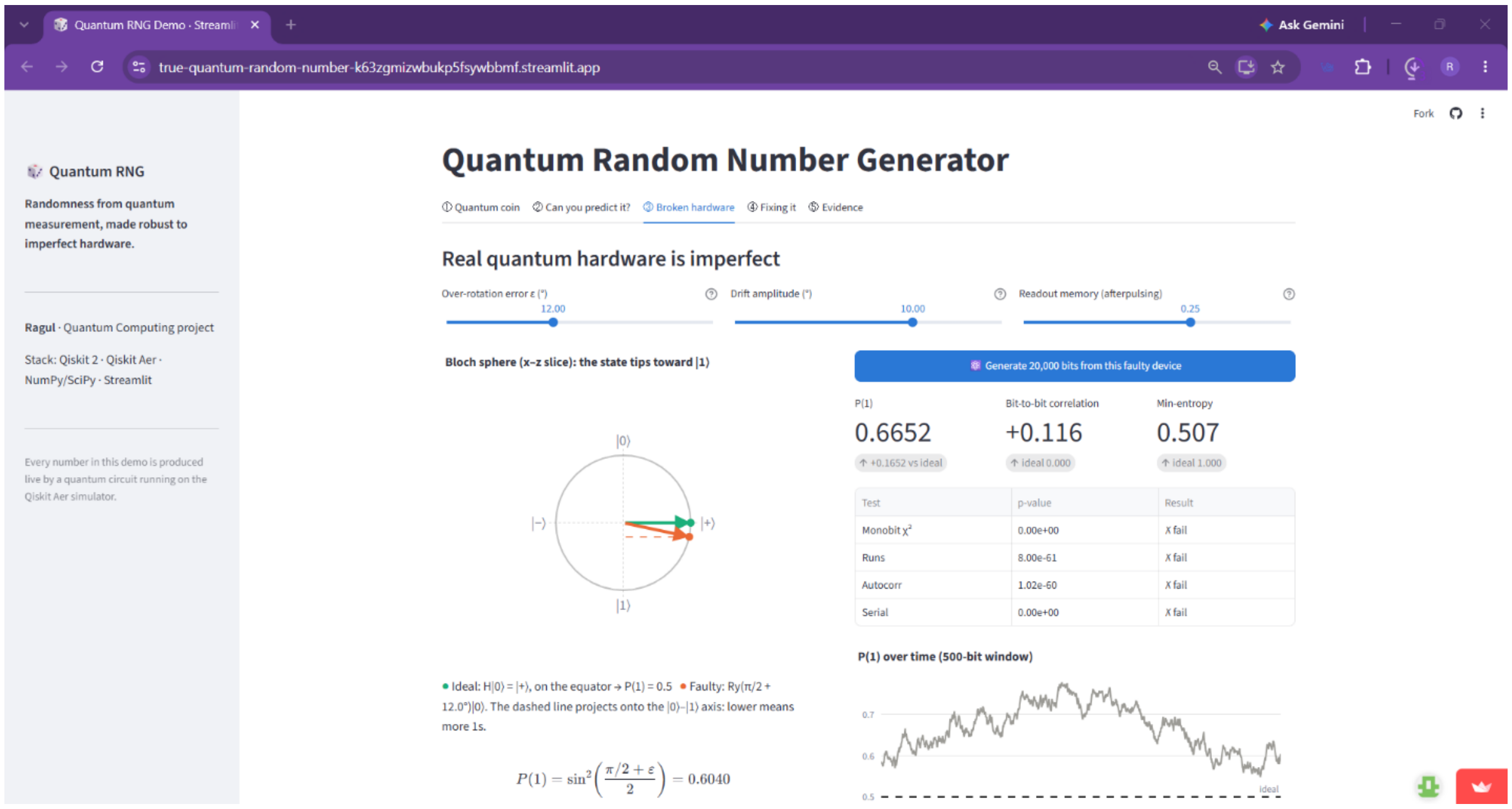

**Figure A5.** Broken hardware tab: faulty device with $\varepsilon = 12°$, drift amplitude 10° and readout memory 0.25. The output has $P(1) = 0.6652$, correlation +0.116 and min-entropy 0.507, and fails all four tests.

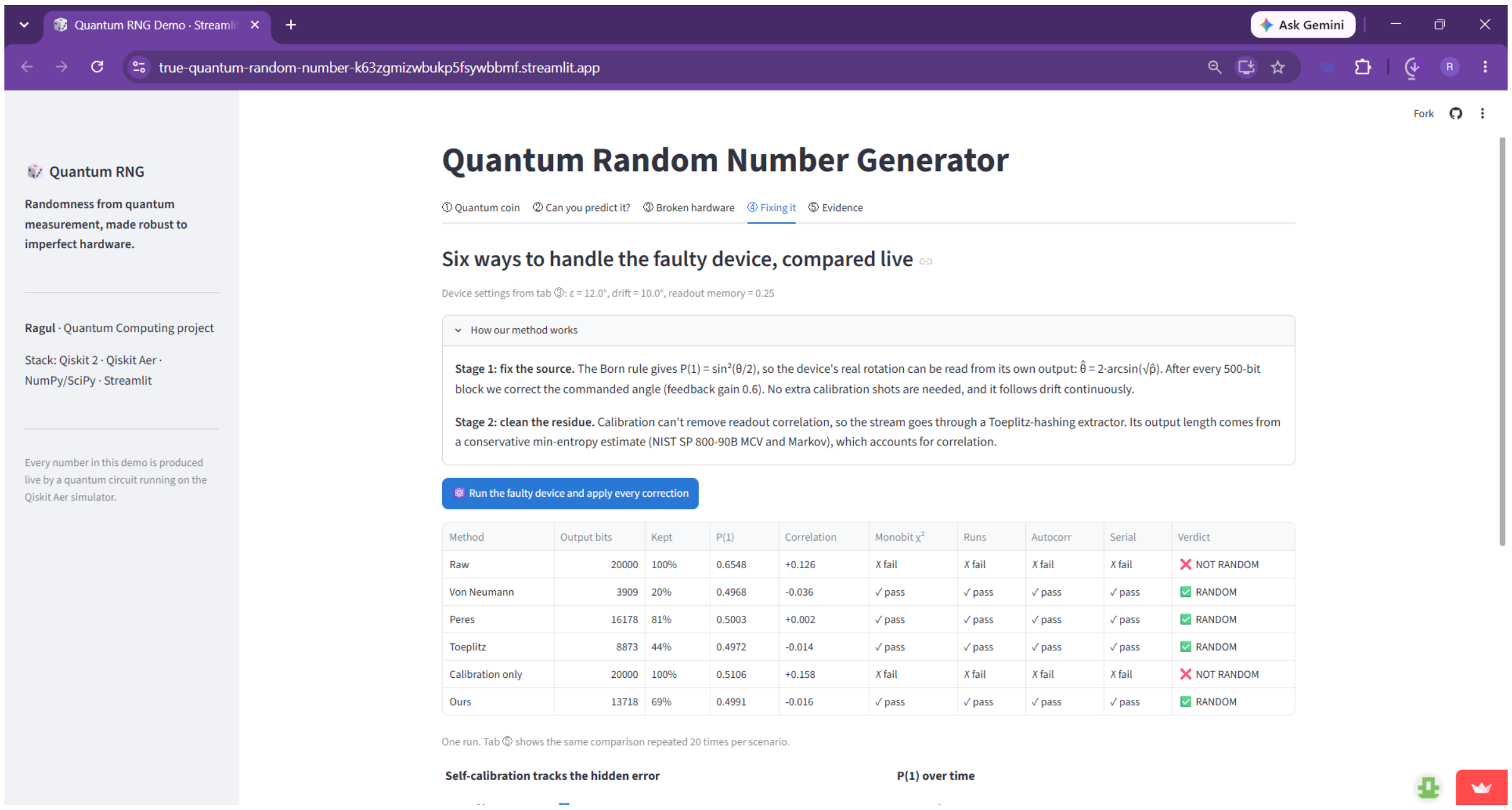

**Figure A6.** Fixing it tab: one run of the faulty device processed by all six methods, with output bits, P(1), correlation and the result of each test.

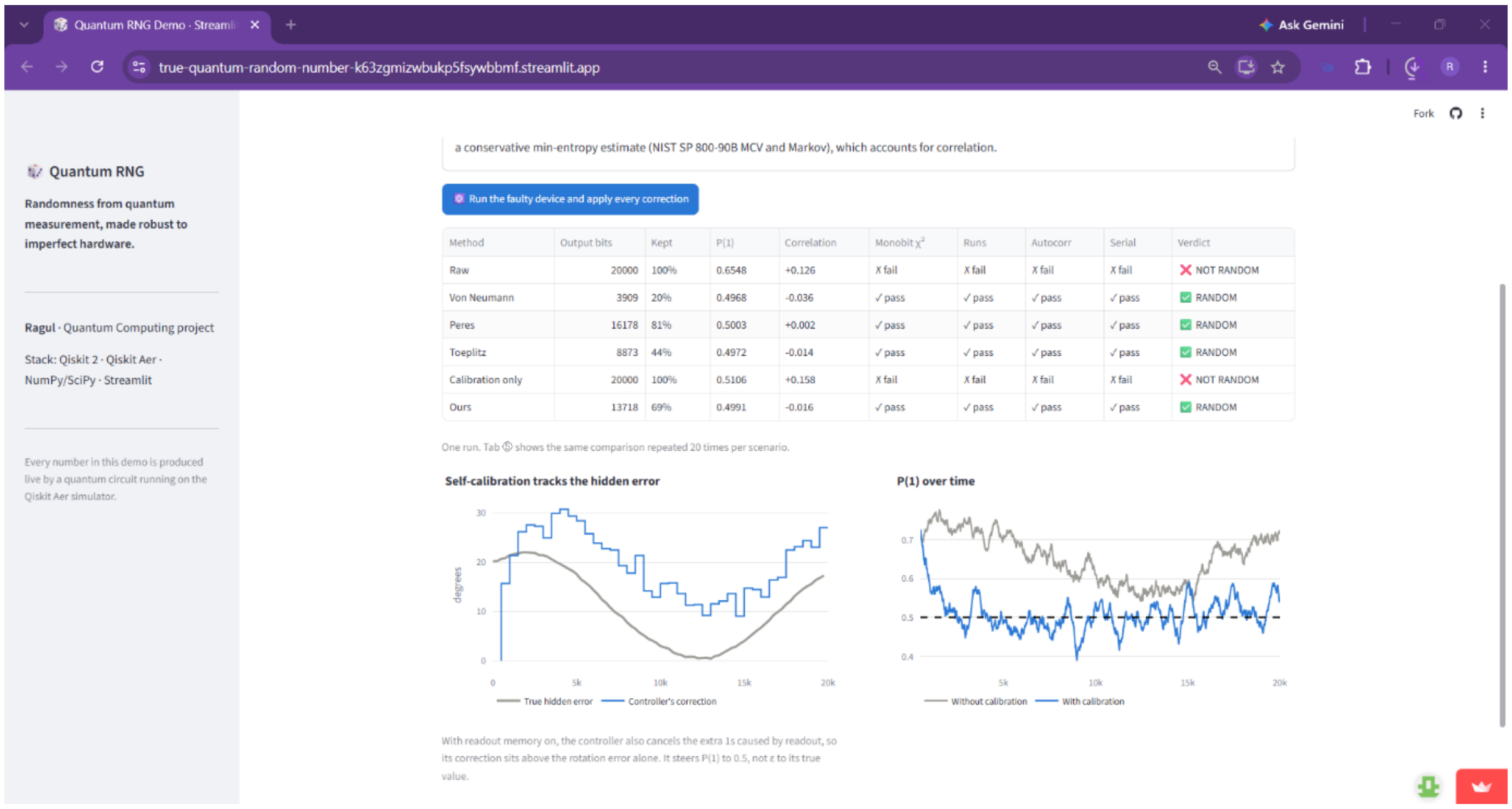

| Method | Output bits | Kept | P(1) | Correlation | Monobit $\chi^2$ | Runs | Autocorr | Serial | Verdict |
|---|---|---|---|---|---|---|---|---|---|
| Raw | 20000 | 100% | 0.6548 | +0.126 | ✗ fail | ✗ fail | ✗ fail | ✗ fail | ❌ NOT RANDOM |
| Von Neumann | 3909 | 20% | 0.4968 | -0.036 | ✓ pass | ✓ pass | ✓ pass | ✓ pass | ✅ RANDOM |
| Peres | 16178 | 81% | 0.5003 | +0.002 | ✓ pass | ✓ pass | ✓ pass | ✓ pass | ✅ RANDOM |
| Toeplitz | 8873 | 44% | 0.4972 | -0.014 | ✓ pass | ✓ pass | ✓ pass | ✓ pass | ✅ RANDOM |
| Calibration only | 20000 | 100% | 0.5106 | +0.158 | ✗ fail | ✗ fail | ✗ fail | ✗ fail | ❌ NOT RANDOM |
| Ours | 13718 | 69% | 0.4991 | -0.016 | ✓ pass | ✓ pass | ✓ pass | ✓ pass | ✅ RANDOM |

**Figure A7.** Fixing it tab (continued): the controller's correction tracking the hidden error, and P(1) over time with and without calibration.

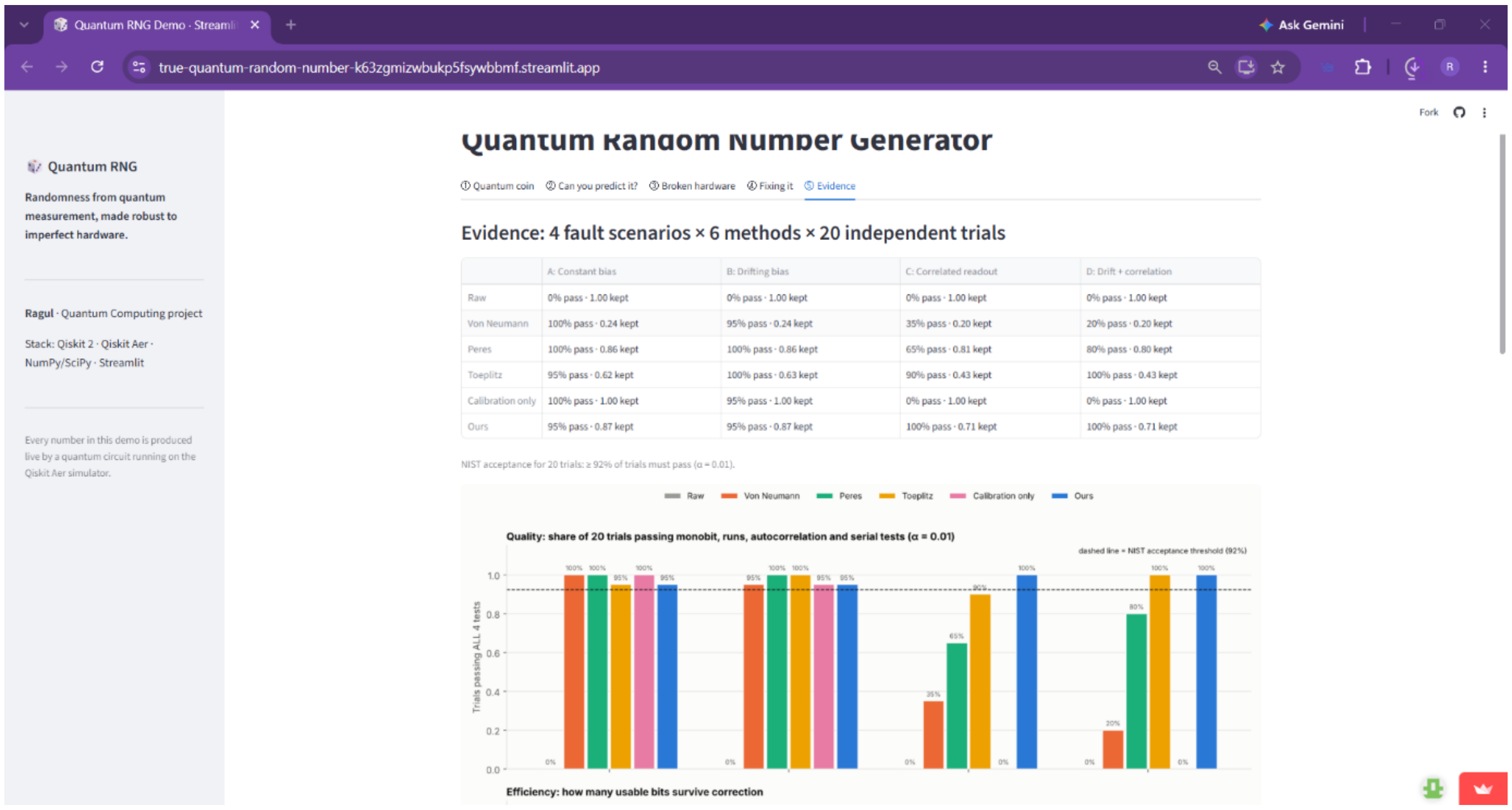

| | A: Constant bias | B: Drifting bias | C: Correlated readout | D: Drift + correlation |
|---|---|---|---|---|
| Raw | 0% pass · 1.00 kept | 0% pass · 1.00 kept | 0% pass · 1.00 kept | 0% pass · 1.00 kept |
| Von Neumann | 100% pass · 0.24 kept | 95% pass · 0.24 kept | 35% pass · 0.20 kept | 20% pass · 0.20 kept |
| Peres | 100% pass · 0.86 kept | 100% pass · 0.86 kept | 65% pass · 0.81 kept | 80% pass · 0.80 kept |
| Toeplitz | 95% pass · 0.62 kept | 100% pass · 0.63 kept | 90% pass · 0.43 kept | 100% pass · 0.43 kept |
| Calibration only | 100% pass · 1.00 kept | 95% pass · 1.00 kept | 0% pass · 1.00 kept | 0% pass · 1.00 kept |
| Ours | 95% pass · 0.87 kept | 95% pass · 0.87 kept | 100% pass · 0.71 kept | 100% pass · 0.71 kept |

**Figure A8.** Evidence tab: four fault scenarios × six methods × 20 trials, with the share of trials passing all four tests against the NIST acceptance bound.

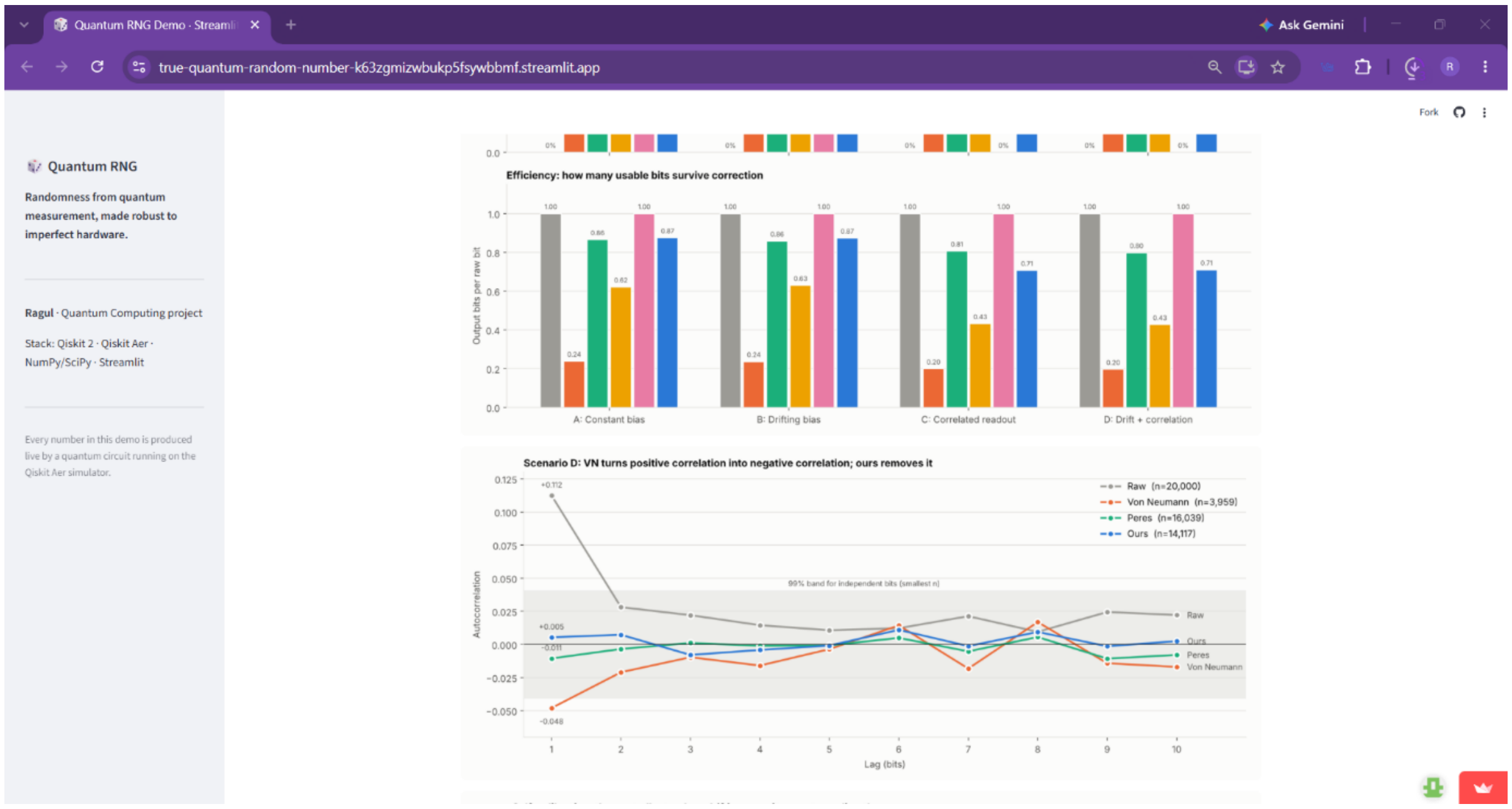

**Figure A9.** Evidence tab (continued): yield of each method, and autocorrelation at lags 1–10 in scenario D.

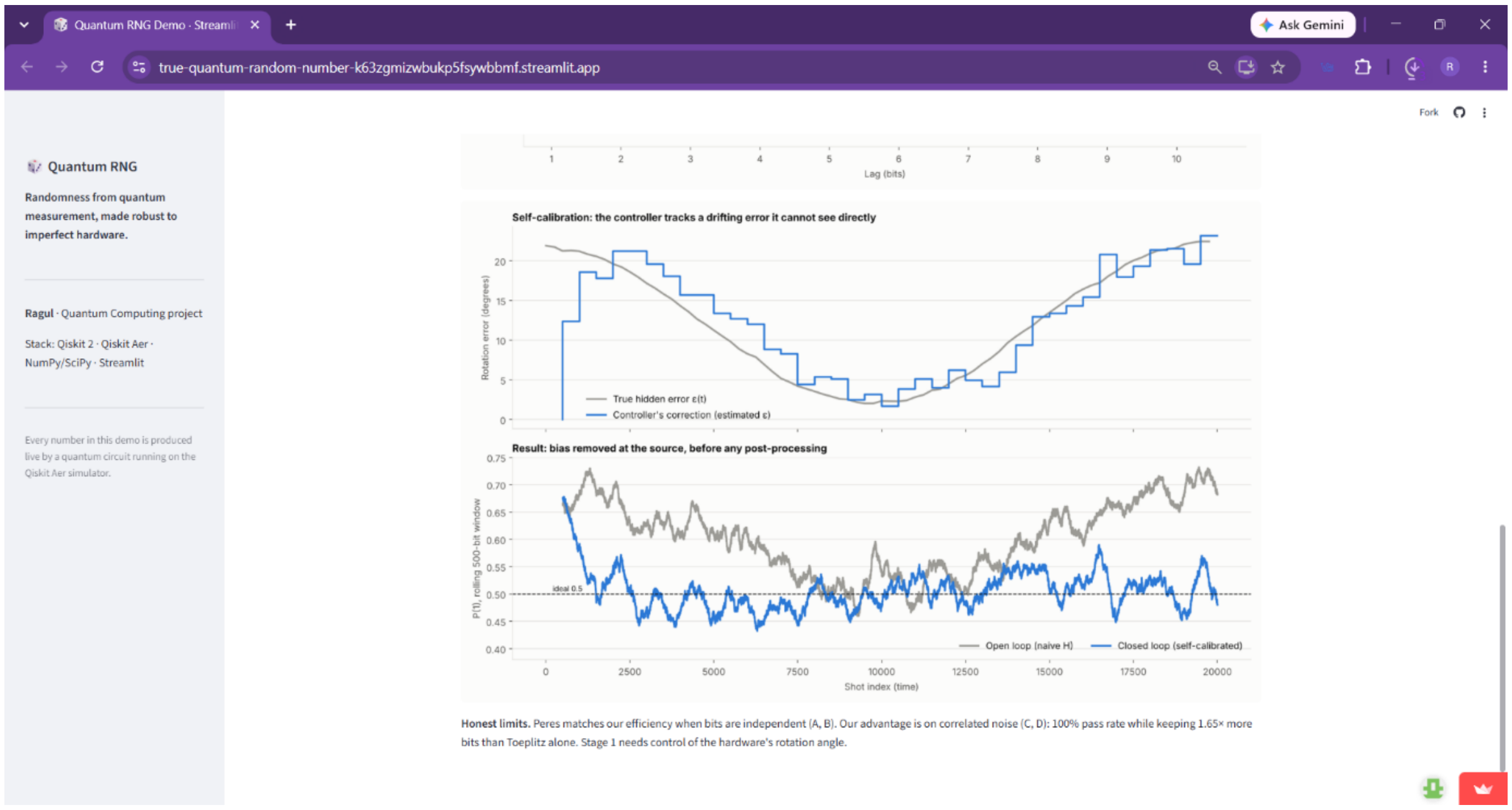

**Figure A10.** Evidence tab (continued): closed-loop calibration tracking a drifting error, and the rolling fraction of ones with and without calibration.